\documentclass{article}

\usepackage{PRIMEarxiv}

\usepackage[utf8]{inputenc} 
\usepackage[T1]{fontenc}    
\usepackage{hyperref}       
\usepackage{url}            
\usepackage{booktabs}       
\usepackage{amsfonts}       
\usepackage{microtype}      
\usepackage{graphicx}       
\usepackage{float}
\usepackage{textgreek}      
\usepackage{amsmath}

\title{Rotation-independent detection of orbital angular momentum in optically emulated polariton vortex lattices}

\author{
  \textbf{Jakub Wro\'{n}ski}$^{1}$, \textbf{Jan Macura}$^{2}$, \textbf{Maciej Pieczarka}$^{2}$, and \textbf{Mateusz Szatkowski}$^{1,*}$\\
  \\
  $^{1}$Wroc\l{}aw University of Science and Technology, Department of Optics and Photonics,\\
  Wybrze\.{z}e Wyspia\'{n}skiego 27, 50-370 Wroc\l{}aw, Poland\\
  $^{2}$Wroc\l{}aw University of Science and Technology, Department of Experimental Physics,\\
  Wybrze\.{z}e Wyspia\'{n}skiego 27, 50-370 Wroc\l{}aw, Poland\\
  $^{*}$\texttt{mateusz.szatkowski@pwr.edu.pl}
}

\begin{document}
\maketitle

\begin{abstract}
The driven-dissipative nature of exciton-polariton condensates influences the dynamics, appearance, and structure of quantum vortices. In confined geometry, spontaneously formed stable rotating vortex lattices are predicted under certain pumping conditions. These lattices carry complex orbital angular momentum, which can serve as their fingerprint. However, due to their extreme rotation speeds, with periods of tens to hundreds of picoseconds, the image blurs in most time-integrated methods, making techniques such as interferometry or diffraction impractical. The development of new techniques that would characterize this type of beam should precede the technical capacity to produce them. Here we optically synthesize such lattices encoded on a spatial light modulator, together with their rotation, and present a simple technique based on a vortex Dammann grating that simultaneously probes the beam with 25 distinct topological charges and determines its dominant component. The method remains independent of the lattice orientation, making it aligned with the time-averaged detection. We examined the performance of the method for synthetic optical fields with up to 17 embedded phase singularities, mimicking expected lattices. We correctly identified the dominant topological charge in all investigated cases. For the 17-vortex lattice, we additionally resolved the component of its inner vortex shell, revealing its internal structure. Eventually, we propose an extension of this technique using an annular aperture scan, giving access to the radial vortex density. Our method provides a ready diagnostic ahead of experimental observation of such lattices.
\end{abstract}


\section{Introduction}

Exciton-polariton condensates are a class of unique driven-dissipative bosonic condensates. They show numerous novel effects absent in their equilibrium counterparts. External driving and particle loss lead to a variety of pattern-forming behaviors. One of the earliest predictions was done early on, namely the spontaneous formation of stable rotating vortex lattices \cite{Keeling2008, Borgh2012, Jheng2022,Sun2019}. Unlike vortex lattices in cold-atom experiments, these form without externally inducing angular momentum in the system. The vortex lattice appears spontaneously in the rotationally symmetric harmonic trap when the pump spot exceeds the Thomas-Fermi radius of the condensate. The rotationally symmetric solution for the ground state becomes unstable due to inward radial supercurrents. Thus, the system acquires a nonzero angular momentum, stabilizing the condensate \cite{Keeling2008,Jheng2022}. In a more experiment-oriented design of a ring-shaped pumping potential, multiply charged vortex solutions were predicted, instead of a vortex lattice \cite{Alperin2021}. Alternatively, specially structured excitation can be used to engineer the angular momentum of the polariton condensate, which has been proven in many experimental realizations \cite{Dall2014,Ma2020,Cookson2021,Gnusov2023}. Nevertheless, non-stationary and spontaneous vortex lattices carry complex optical orbital angular momentum (OAM), a robust property of the system that does not depend on the lattice orientation and can be directly measured in the laboratory \cite{Ma2020,Berger2020}.

Therefore, direct measurement of the OAM content in such lattices is an important aspect of characterizing these systems. Still, this remains challenging due to their ultra-high rotation frequency \cite{Borgh2012}. This feature disqualifies OAM detection methods that rely on direct phase retrieval, including interferometry. Despite their accuracy, interferometric methods, which revealed pinned polariton vortices \cite{Lagoudakis2008}, fail when applied to rapidly changing OAM content or dynamic intensity fluctuations, as the interference pattern blurs, unless spectrally selective detection is used \cite{Borgh2012}. A promising alternative is to correlate the beam's spatial intensity distribution with its OAM content.

Such methods can be broadly divided into two groups. The first relies on the spatial features of the intensity pattern, whose shape or orientation becomes the fingerprint of the carried topological charge. Examples of this include astigmatism transformation \cite{Vaity2013, Alperin2016, Volyar2019}, and diffraction by specific apertures such as a triangular aperture \cite{deAraujo2011}, a multi-pinhole plate \cite{Guo2009}, an edge \cite{MendozaCastro2019}, or angular double slits \cite{Zhu2016}. More recently, convolutional neural networks (CNNs) have been trained to improve these techniques and enhance their accuracy \cite{Wang2024, Liu2019, Zhou2024}. CNNs have also localized individual vortex cores in Bose--Einstein condensate density images \cite{Metz2021}, but this yields vortex positions rather than OAM content.

Rotating vortex lattices remain challenging for all these approaches. First, such lattice contains multiple, spatially separated phase singularities rather than a single on-axis singularity as in a high-order Laguerre-Gaussian (LG) mode. Second, the lattice, and therefore its diffraction pattern, co-rotates with the beam. At rotation periods of tens to hundreds of picoseconds, expected for exciton-polariton condensates \cite{Borgh2012}, single-frame acquisition is inaccessible, and any finite exposure averages over the rotation angle, smearing out the angular structure on which these methods rely.

The second group, based on modal decomposition, avoids both problems by projecting the beam onto an OAM eigenbasis and measuring the intensity associated with each component. OAM mode sorters map each component onto distinct output positions, using cascaded interferometers \cite{Leach2002}, custom refractive elements \cite{Lavery2012}, or phase transformations with cascaded, precisely aligned spatial light modulators (SLMs) \cite{Lavery2011,Mirhosseini2013}. Complex-conjugate projection onto individual LG modes \cite{Pinnell2020} avoids this complexity but instead typically probes one mode per measurement. Orthogonal diffraction gratings combine both advantages: they rely on a single diffractive element with an optional dynamics added if utilized through SLM or DMD, and they sort multiple OAM components into separate diffraction orders simultaneously \cite{Golub1996,Gibson2004,Fu2016}.

In this work, we present a proof-of-concept experiment in which rotating vortex lattices in a polariton condensate are optically simulated using an SLM. We then apply a $5\times5$ Dammann grating \cite{Fu2016} to decompose the beam into its OAM components and, a time-averaged detection, being insensitive to lattice rotation, experimentally identify the dominant topological charge for different lattice configurations. This method is simple to implement, requires only a single reflection from a diffractive element, and is compatible with both SLMs and DMDs. The set of detecting charges is an intrinsic parameter of the grating design, allowing 25 distinct OAM states, to be measured simultaneously in a single time-averaged acquisition.

\section{Methods}

The experiment comprises two stages: generation of structured optical fields, emulating the dynamical polariton condensate vortex lattices carrying orbital angular momentum, and their subsequent detection. Sec.~\ref{sec:setup} describes the shared optical setup, Sec.~\ref{sec:generation} the field-generation procedure, and Sec.~\ref{sec:detection} the OAM-detection method.

\subsection{Experimental setup}
\label{sec:setup}

A linearly polarized HeNe laser ($\lambda = 632.8$ nm) is expanded and directed onto SLM1 (Holoeye GAEA, $3840 \times 2160$ pixels, $3.74$ \textmu m pixel pitch). The polarization orientation is controlled by half-wave plate (HWP1) to ensure maximum diffraction efficiency of the SLM1 displaying the hologram $H_\alpha(x,y)$ . The field $E_\alpha(x,y)$ is therefore carried in the first diffraction order towards SLM2. A flip mirror switches the beam between two paths: a monitoring path, further imaged on Camera 2, providing a real-time preview of the generated field $E$, and an analysis path, where the field is directed to SLM2 (Holoeye LCR-2500, 19 \textmu m pixel pitch), which performs OAM detection through the $5 \times 5$ Dammann grating. The optical path lengths from L4 to Camera 2 and from L4 to SLM2 are equal, so Camera 2 observes the field in a plane equivalent to the SLM2 plane. Half-wave plate HWP2 and polarizer P ensure maximum phase modulation of SLM2, which uses twisted nematic liquid crystals to modulate the beam. Lastly, the detector Camera 1 registers multiple diffraction orders that probe the measured field and provide information about its OAM content.

\begin{figure}[htbp]
\centering
\includegraphics[width=\textwidth]{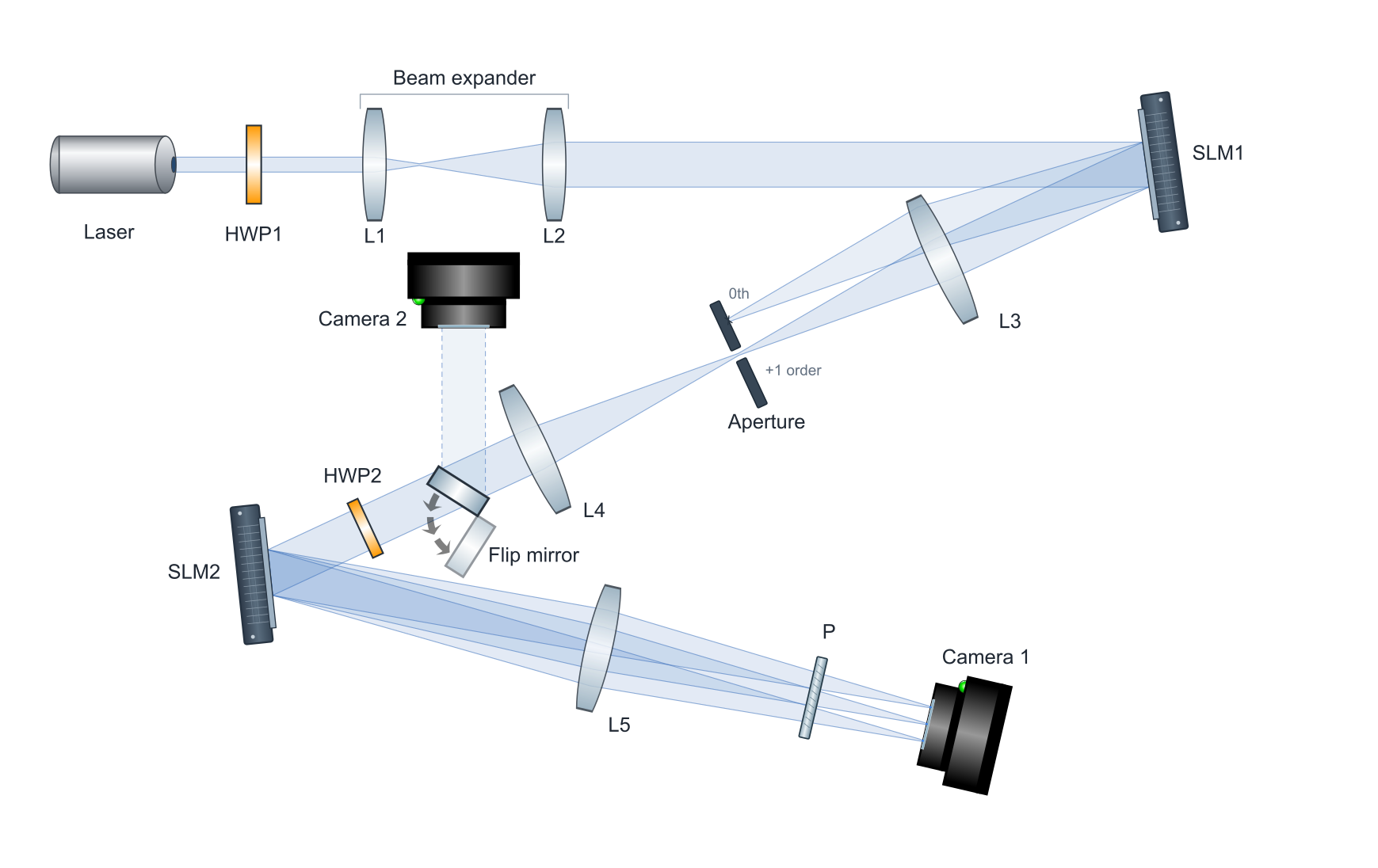}
\caption{Scheme of the experimental setup for simultaneous generation of the field, its live preview, and the detection of its net OAM content.}
\label{fig:Setup}
\end{figure}

\subsection{Generation of rotating vortex lattices}
\label{sec:generation}

To experimentally mimic the generation of rotating vortex lattices, we numerically solve the open-dissipative Gross-Pitaevskii equation for exciton-polariton condensates, presented in \cite{Keeling2008,Borgh2012,Jheng2022,Sun2019} to generate the complex field to be subsequently used to construct the holograms for display at the SLM. We followed the same procedure as shown in \cite{Sun2019}, using the adiabatic elimination of the reservoir dynamics. We consider the polariton condensate that is trapped in the static harmonic potential. Furthermore, we followed the transformation of the model parameters into the dimensionless form. The condensate field evolves according to the dynamical equation:
\begin{equation}
i\frac{\partial \psi}{\partial t} = \left[-\nabla^2 + r^2 + g|\psi|^2 + i\left(\gamma(r) - \sigma|\psi|^2\right)\right]\psi
\end{equation}
where $\psi$ is the complex condensate wave function, $g$ denotes the effective polariton-polariton interaction constant, $\gamma$ is the effective pumping rate, which also encompasses linear loss, and $\sigma$ describes the effective gain saturation rate. $r$ is the spatial coordinate, so the term $r^2$ describes the normalized parabolic potential $V(r)=\frac{1}{2}m\omega^2r^2$ (where $m$ is the polariton effective mass and $\omega$ is the trap frequency) experienced by the polariton cloud. The dimensionless equation is solved in natural units, such as the natural length scale for the harmonic trap $\Lambda=\sqrt{\hbar/m\omega}$ and the time scale $\tau=2/\omega$. As shown in \cite{Keeling2008,Sun2019,Jheng2022}, different stable rotating vortex-lattice configurations can be obtained by varying the pumping parameters. This enables control of the number of singularities within the generated lattice, further impacting the OAM carried by the beam. We use the pump parameters from \cite{Sun2019} to generate vortex lattices with varying charge numbers. In the numerical simulation, we set the initial wavefunction to random noise and let it evolve until it reaches a stable solution, consistent with the vortex configurations reported in \cite{Sun2019}. We make the developed code available in the open access \cite{macura_kod_github_2026_24569996}.

The stable vortex solutions \cite{Keeling2008,Borgh2012,Sun2019} rotate at constant angular velocities, which effectively blurs the vortex pattern \cite{Borgh2012}. In all lattice configurations considered here, the constituent vortices are singly charged and share a common sign. Hence, the net topological charge of the lattice, i.e., the total phase winding along a closed loop enclosing all vortices, equals the number of vortices $q$. In perfectly symmetrical experiments, the orientation of such a vortex lattice is expected to be random. However, typical experiments are done in samples characterized by naturally occurring symmetry-breaking ingredients, like defects, polarization splitting, or pump polarization and asymmetry \cite{Berger2020,Panico2023}.

\begin{figure}[htbp]
\centering
\includegraphics[width=\textwidth]{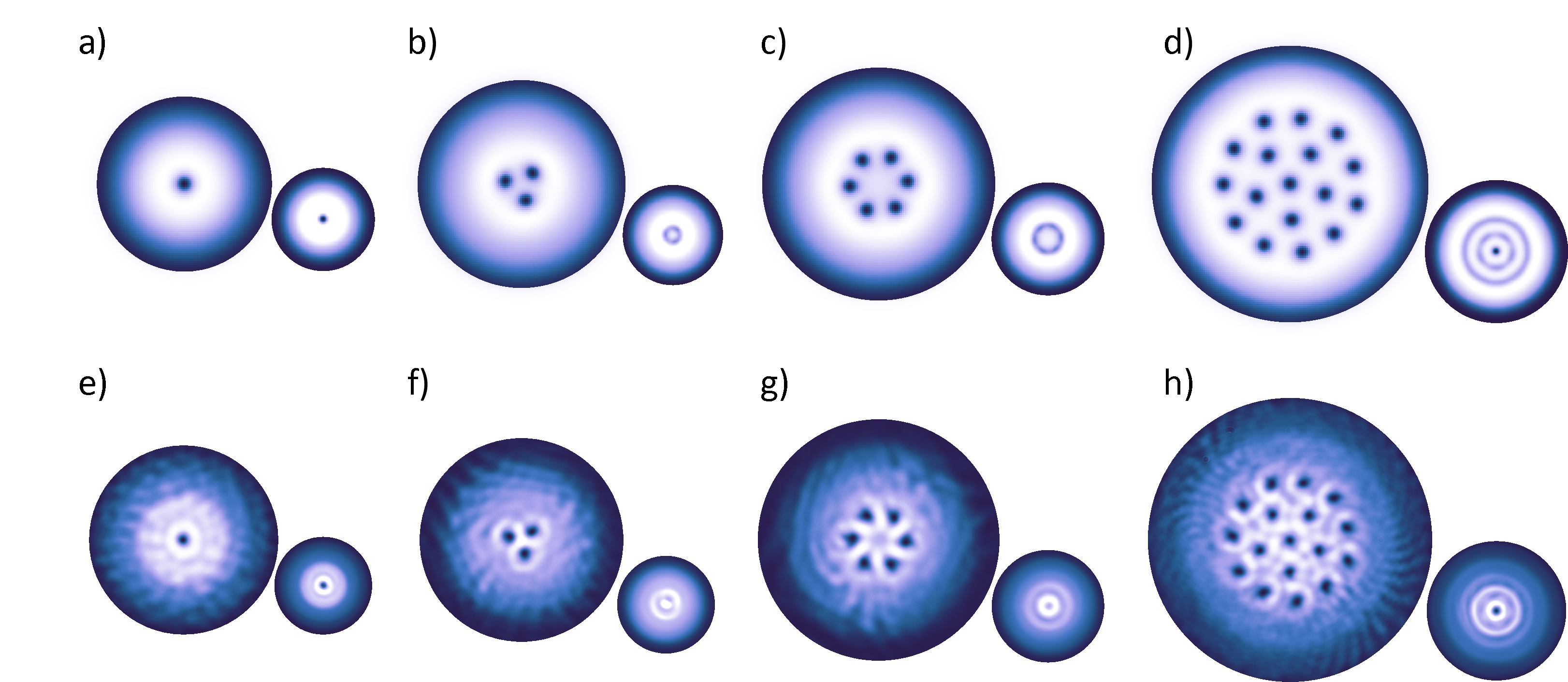}
\caption{Vortex lattice fields with a,e) $q=1$, b,f) $q=3$, c,g) $q=6$, d,h) $q=17$. a--d) Simulated single frames of the field e--h) corresponding experimental single frames of the generated optical fields registered by Camera~2. Insets on each subfigure present the intensity averaged over a full rotation of the field.}
\label{fig:Generated_beams}
\end{figure}

Following this procedure, we obtained four stable lattice configurations with $q=1$, 3, 6, and 17 vortices, which serve as the test fields throughout this work. Numerically determined polariton densities $|\psi|^2$ of the stable vortex lattice solutions are presented in Fig.~\ref{fig:Generated_beams}a--d. Fig.~\ref{fig:Generated_beams}b--d show examples where $q>1$, thus vortices are displaced from the optical axis and arranged in concentric shells. Within each annular region between consecutive shells, the phase winds by the charge enclosed by that region. Consequently, the detected OAM spectrum of the field will not form a single component. Instead, it is dominated by $l_0=q$, but also contains weaker components at the charges enclosed by the inner shells. This feature paves the way towards visualizing the beam structure, but also will be further visible in both numerical and experimental results.

The complex field $\psi$ is used as an input of the complex electric field to be encoded onto the SLM, since the light emitted from the microcavity carries the phase of the condensate wavefunction \cite{Ma2020}. The final phase-only hologram displayed on the SLM has been created using the blazed grating intensity-masking technique \cite{Kirk1971, Davis1999, Bolduc2013}, with the modulation depth and bias adapted empirically for our SLM's phase response.

The field to be generated, $E$, is the simulated wave function $\psi$, normalized to its maximum amplitude and sampled on the SLM1 pixel grid, $E(x,y)=\psi(x,y)/\max|\psi|$, so that $|E|\le 1$. This field can be written as $E(x,y)=|E(x,y)|e^{i\Phi(x,y)}$. For a rotation of the transverse coordinates $(x,y)$ by angle $\alpha$, we define the rotated field $E_\alpha(x,y) \equiv E\big(R_{\alpha}(x,y)\big)$, with amplitude $A_\alpha(x,y)\equiv|E_\alpha(x,y)|$ and phase $\Phi_\alpha(x,y)\equiv\arg[E_\alpha(x,y)]$. We further define
\begin{equation}
    \Theta_\alpha(x,y) \equiv \mathrm{Mod}\big[\Phi_\alpha(x,y)+\phi_{\mathrm{g}}(x,y),\,2\pi\big],
\end{equation}
where $\phi_{\mathrm{g}}(x,y)=2\pi(g_x x + g_y y)$ is the phase of a blazed grating with spatial frequencies $g_x$ and $g_y$, and $\mathrm{Mod}[\cdot,2\pi]$ wraps its argument into $[0,2\pi)$. The rotated field is then encoded onto the phase-only hologram as
\begin{equation}
    H_\alpha(x,y) = \frac{1+A_\alpha^2(x,y)}{4} + \frac{A_\alpha(x,y)}{2}\Big(\Theta_\alpha(x,y)-\pi\Big).
    \label{eq:hologram}
\end{equation}

Fig.~\ref{fig:Generated_beams}e--h presents single frames of the optical fields recorded by Camera 2, based on the simulated polariton vortex lattices. To mimic actual experimental conditions, where the lattices are expected to rotate much faster than the integration time of the equipment, we took advantage of the dynamic character of the SLM and varied the field's orientation by rotating it by $\alpha = 0^\circ$ to $330^\circ$ in $30^\circ$ increments. The corresponding holograms were displayed on SLM1 at a switch rate of 10~Hz, and the time integration was reproduced by averaging the camera frames over full rotations. For full rotation, see Video 1 and 2 in Supplementary Materials \cite{supplementary}. This enforced rotation is crucial to determine whether the proposed OAM detection method remains unaffected by the field's rotation.

\subsection{OAM detection with a Dammann vortex grating}
\label{sec:detection}

To analyze the OAM content of the incoming field, we employ a Dammann grating that aims to create an array of equally spaced, uniform-intensity beams, each of which senses a particular OAM value. The code used to generate the grating is openly available on GitHub \cite{wronski_2026_24355579}. Let $(x,y)$ denote the SLM pixel coordinates and $\varphi=\arg(x+iy)$ the azimuthal angle. For this purpose, two blazed carrier ramps, with spatial frequencies $f_x$ and $f_y$, are each combined with a vortex term of topological charge $l_1$ and $l_2$:
\begin{equation}
    \Gamma_x = 2\pi f_x x + l_1\varphi \pmod{2\pi}, \qquad
    \Gamma_y = 2\pi f_y y + l_2\varphi \pmod{2\pi}.
\end{equation}
Normalizing each phase to $u_x=\Gamma_x/2\pi\in[0,1)$ and $u_y=\Gamma_y/2\pi\in[0,1)$, a binary mask is obtained from three transition points $t_1,t_2,t_3$:
\begin{equation}
    m(u) = \begin{cases} 1, & t_1\le u<t_2 \text{ or } u\ge t_3, \\ 0, & \text{otherwise,}\end{cases}
\end{equation}
applied separately to give $m_x=m(u_x)$ and $m_y=m(u_y)$, with $t_1,t_2,t_3$ taken from the optimized Dammann transition-point solution that equalizes the intensity of the $M=5$ central diffraction orders \cite{Zhou1995}.

The two binary gratings $m_x,m_y$ were combined by a modulo-2 (XOR) sum to obtain the two-dimensional $5\times5$ Dammann vortex grating,
\begin{equation}
    D(x,y) = m_x \oplus m_y,
\end{equation}
so that diffraction order $(m,n)$ with $m,n\in\{-2,\dots,2\}$ carries topological charge $l(m,n)=m\,l_1+n\,l_2$ \cite{Zhang2010}. We chose $l_1=1$ and $l_2=Ml_1=5$, which makes these 25 values unique and contiguous, spanning $l\in\{-12,\dots,12\}$.
The detection principle relies on the collapsing to a Gaussian-like spot in order $(m,n)$ when the incident charge satisfies $l_0=-l(m,n)$, this grating alone detects $l_0\in\{-12,\dots,12\}$. To extend the detection range as in \cite{Fu2016}, the grating was integrated with an additional spiral phase of order $l_p$:
\begin{equation}
    \Phi_{\text{total}}(x,y) = \big[\pi D(x,y) + l_p\varphi(x,y)\big] \bmod 2\pi.
\end{equation}
Choosing $l_p=-12$ shifts the array charge to $l(m,n)+l_p\in\{-24,\dots,0\}$, giving a detectable range $l_0\in\{0,\dots,24\}$; choosing $l_p=+12$ gives the complementary range $l_0\in\{-24,\dots,0\}$. In a real experiment, the angular momentum sign should be tested in both directions to determine the dominant circulation of the polariton vortex lattice \cite{Ma2020,Berger2020}. Finally, $\Phi_{\text{total}}(x,y)$ was mapped to an 8-bit grayscale hologram and uploaded to SLM2.

The insensitivity to rotation follows from the OAM expansion of the incident field: a rotation by an angle $\alpha$ gives
\begin{equation}
    E_\alpha(r,\varphi)=E(r,\varphi-\alpha)=\sum_{l}\big[c_l(r)\,e^{-il\alpha}\big]\,e^{il\varphi},
    \label{eq:oam_rotation}
\end{equation}
where $c_l(r)$ is the radial amplitude of the component with charge $l$. The rotation thus only adds a constant phase to each component. Since the intensity at the centre of the collapsed spot in order $(m,n)$ is determined solely by the component $l=-\big(l(m,n)+l_p\big)$, it is independent of $\alpha$, while weak interference terms from neighboring components within the marker cluster, $\propto e^{-i(l-l')\alpha}$, vanish upon averaging over a full rotation. This requires the rotation axis of the lattice to coincide with the grating center, achieved during the calibration of the setup. This central intensity, $\propto\left|\int c_l(r)\,r\,dr\right|^2$, projects each $l$ onto a single radial mode, it therefore identifies the dominant topological charge, but the full OAM spectrum would also require resolving $p$.

\begin{figure}[htbp]
\centering
\includegraphics[width=\textwidth]{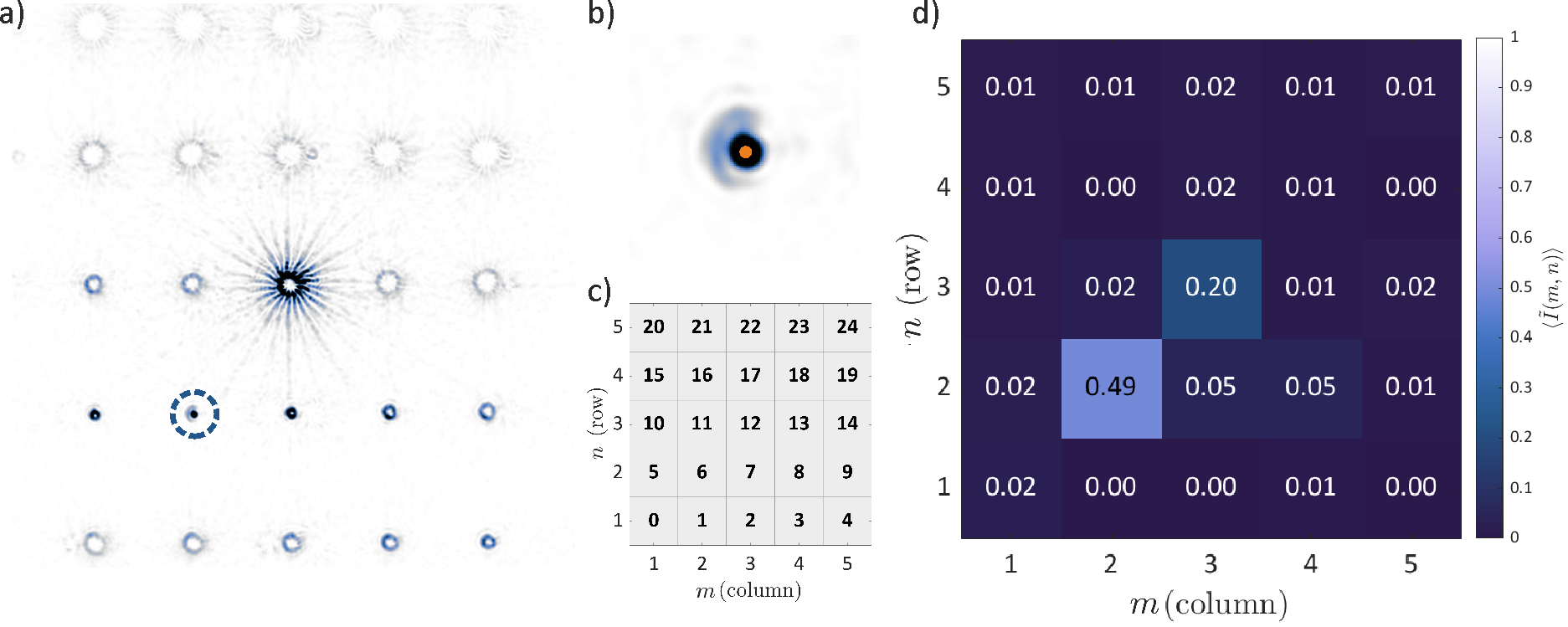}
\caption{Scheme of the experimental detection procedure. a) Shows a single frame of the registered vortex Dammann grating ($l_p=-12$), illuminated by an LG mode with $l_0=6$. The collapsed Gaussian-like spot (dashed circle; $m=2$, $n=2$) identifies the detected topological charge. b) Marker cluster (orange) defined within a single collapsed spot. Sweeping $l_0$ over the full detectable range yields all 25 marker clusters. c) Mapping between the diffraction order $(m,n)$ and the detected topological charge $l_0$. d) Example of a frame-averaged fractional intensity $\langle\tilde{I}(m,n)\rangle$ measured within the marker clusters for the rotating $q=6$ lattice.}
\label{fig:Detection_scheme}
\end{figure}

Fig.~\ref{fig:Detection_scheme} shows the scheme of the detection process. The purpose of the calibration is to map each diffraction order $(m,n)$ to its position on the detector. For this purpose, SLM1 displays a Laguerre-Gaussian (LG) mode with radial index $p=0$ and topological charge $l_0$, swept in turn over the full detectable range. For each value of $l_0$, the diffraction order satisfying $l(m,n)+l_p=-l_0$ collapses to a Gaussian-like spot, revealing its position on the detector. Such a collapse also achieves the on-axis alignment between the incoming field and the grating center \cite{Pinnell2020, Zhao2017-hc}. Any misalignment can be addressed by a mathematical translation of the hologram displayed on the SLM2 to achieve the above. Fig.~\ref{fig:Detection_scheme}a shows the single calibration frame obtained for LG with $l_0=6$ and $l_p=-12$, and the collapsed Gaussian-like spot is indicated by a dashed circle. Sweeping $l_0$ over the full range thus maps every diffraction order to its detector position. Due to the imaging optics, the detected pattern is rotated by $180^\circ$ with respect to the grating coordinates, so that order $(m,n)$ appears at the position of $(-m,-n)$. Within each collapsed spot, we defined a fixed cluster of pixels probing its intensity in the chosen order, used unchanged for the remainder of the experiment (Fig.~\ref{fig:Detection_scheme}b presents a single case). To probe the OAM content of the vortex lattices, the intensity within each of the 25 marker clusters was measured for every acquired frame and normalized by their sum, giving the fractional intensity $\tilde{I}(m,n)$ per diffraction order whose charge assignment is fixed by the marker matrix shown in Fig.~\ref{fig:Detection_scheme}c. Averaging over frames of the rotating lattice yields the frame-averaged intensity histogram $\langle\tilde{I}(m,n)\rangle$, shown for the $q=6$ lattice in Fig.~\ref{fig:Detection_scheme}d. This procedure identifies the incoming field's dominant, integer topological charge.

\section{Results}

\subsection{Experimental demonstration}

\begin{figure}[htbp]
\centering
\includegraphics[width=\textwidth]{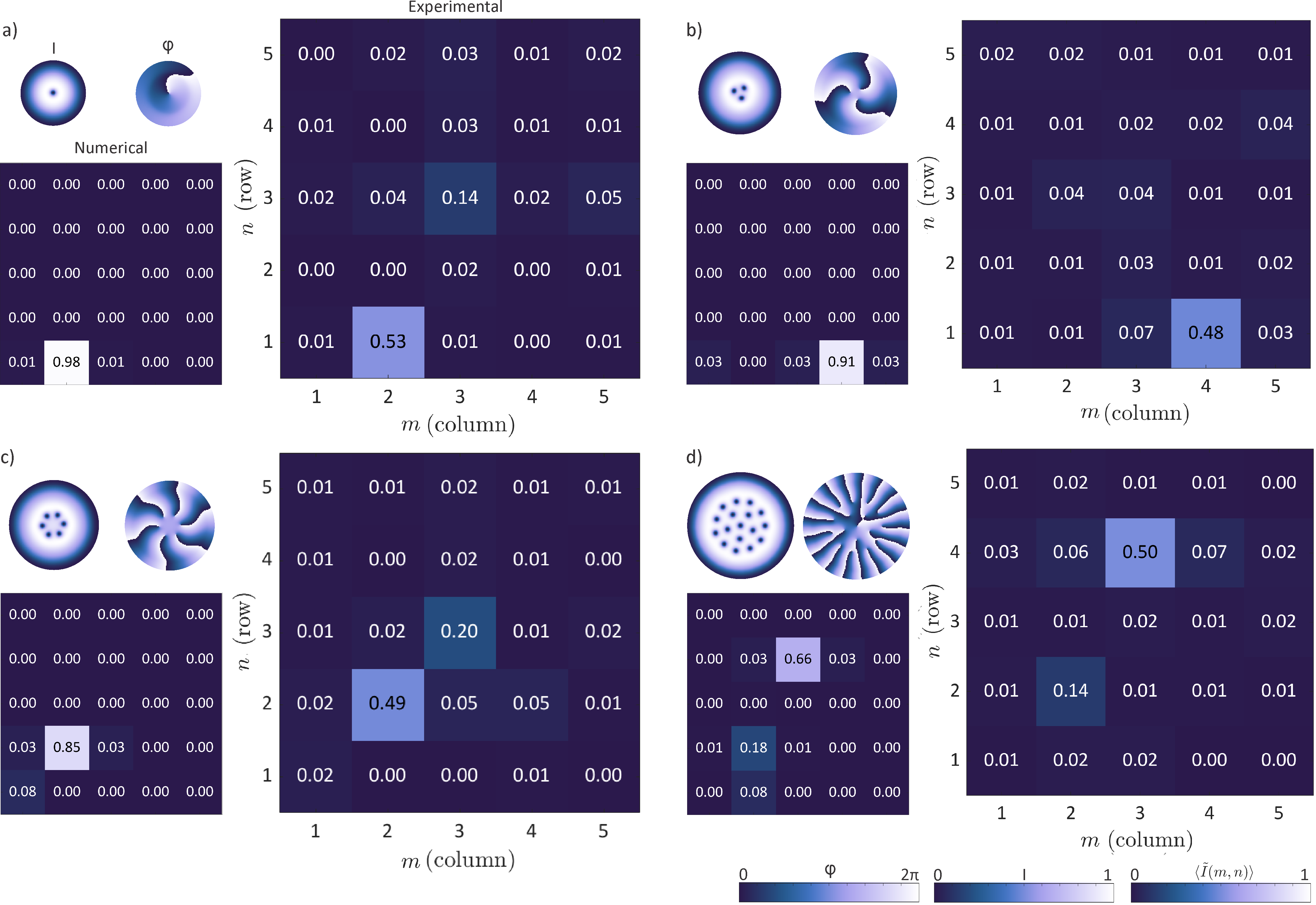}
\caption{Comparison of the numerical and experimental results for generated vortex lattice of a) $q$=1, b) $q$=3, c) $q$=6, d) $q$=17. Each figure presents the simulated intensity $I$ and phase $\varphi$ distribution (top left), numerical histogram (bottom left), and experimental histogram (right) with the fractional $\tilde{I}(m,n)$ per diffraction order.}
\label{fig:Results}
\end{figure}

In the experiment, we measured the four distinct examples of the incoming field $E$, corresponding to each case of stable vortex lattices presented in Fig.~\ref{fig:Generated_beams}. Each field was displayed on the SLM1, while its rotation was achieved by 12 subsequent holograms displayed in a loop at 10~Hz, each hologram corresponding to a different rotation stage of the field within one complete $360^\circ$ rotation. Both direct imaging of $E$ (see Video 1 in \cite{video1}) and detection after the analyzing grating on SLM2 (see Video 3 in \cite{video3}) were recorded at a camera frame rate of 10~Hz, so that each frame integrates over approximately half a rotation. An additional direct-imaging example was recorded at a camera frame rate of 60~Hz \cite{video2}, resolving individual rotation stages. Camera exposure times were selected independently for direct imaging and detection, with the exposure values and acquisition details provided in the supplementary material. Further, the intensities within the diffraction orders were averaged over the acquired frames to obtain $\tilde{I}$ and construct the normalized experimental histograms. The normalized intensity within each diffraction order for a particular field $E$ is shown in Fig.~\ref{fig:Results}. Each subfigure presents the intensity and phase distributions of the simulated field, followed by the numerical decomposition detecting the dominant integer topological charge, and finally the experimentally measured histogram, which corresponds to the numerical results. The numerical histograms were obtained by propagating $E_\alpha$ through the grating $\Phi_{\text{total}}$ to the Fourier plane, using identical analysis as in the experiment and averaging over all orientations of the $E_\alpha$.

We successfully detected the dominant topological charge in all measured cases. However, the intensity gap between the numerical and experimental peaks is visible, reaching 0.98 vs 0.53 (Fig.~\ref{fig:Results}a) and 0.66 vs 0.50 (Fig.~\ref{fig:Results}d), representing the largest and smallest gaps observed, respectively. We associate this effect with the intensity leaking to the neighboring orders, especially visible in the central marker for Fig.~\ref{fig:Results}a and Fig.~\ref{fig:Results}c. This marker coincides with the undiffracted zero order of SLM2 (Fig.~\ref{fig:Detection_scheme}a) and is therefore contaminated by unmodulated light. Nevertheless, it did not affect the identification of the correct peak order. Since the $q=1$ lattice is a single on-axis vortex, the $q=3$, 6, and 17 lattices constitute the actual test of rotation independence.

The method also successfully measured higher topological charges such as $q=17$, being the most complex lattice analyzed in the experiment, as shown in Fig.~\ref{fig:Results}d. Besides the main component at $l=17$, both histograms contain a component at $l=6$ (0.18 numerically, 0.14 experimentally) and a weaker one at $l=1$, which experimentally is indistinguishable from the background. Their origin becomes clear from the lattice structure (Fig.~\ref{fig:Generated_beams}d): a central vortex, surrounded by a ring of 5 vortices and an outer ring of 11 vortices. A circle drawn inside the first ring encloses only the central vortex, so the phase along it winds by 1; a circle between the two rings encloses $1+5=6$ vortices; and a circle outside both rings encloses all $1+5+11=17$. Each annular region of the field therefore carries a different OAM, which the grating detects as separate components at $l=1$, 6, and 17.

The efficiency of our method is summarized in Table~\ref{tab:power}. Importantly, we have used a highly attenuated laser beams of sub-\textmu W powers, emulating real signals of polariton condensates. Lower intensities could be measured on optimized, near 100\% QE scientific CCD cameras. Nevertheless, in all tested cases, the throughput, defined as the total power after SLM2 relative to that after SLM1, is above 50\%, proving its high efficiency and robustness.

\begin{table}[htbp]
\centering
\caption{Beam power measured immediately after SLM1 and after the SLM2 for each vortex lattice case, averaged over a 60~s acquisition window ($\sim$11,700--12,000 samples per measurement). Uncertainties are the standard deviation over the acquisition window.}
\label{tab:power}
\begin{tabular}{cccc}
\toprule
$q$ & Power after SLM1 [nW] & Power after SLM2 [nW] & Throughput \\
\midrule
1  & $109.5 \pm 1.72$ & $73.8 \pm 0.62$  & 67.5\% \\
3  & $116.6 \pm 0.83$ & $76.8 \pm 0.84$  & 65.9\% \\
6  & $118.0 \pm 0.36$ & $76.6 \pm 1.05$  & 64.9\% \\
17 & $221.1 \pm 0.47$ & $126.6 \pm 0.93$ & 57.3\% \\
\bottomrule
\end{tabular}
\end{table}

\subsection{Towards the local vortex density}

\begin{figure}[htbp]
\centering
\includegraphics[width=\textwidth]{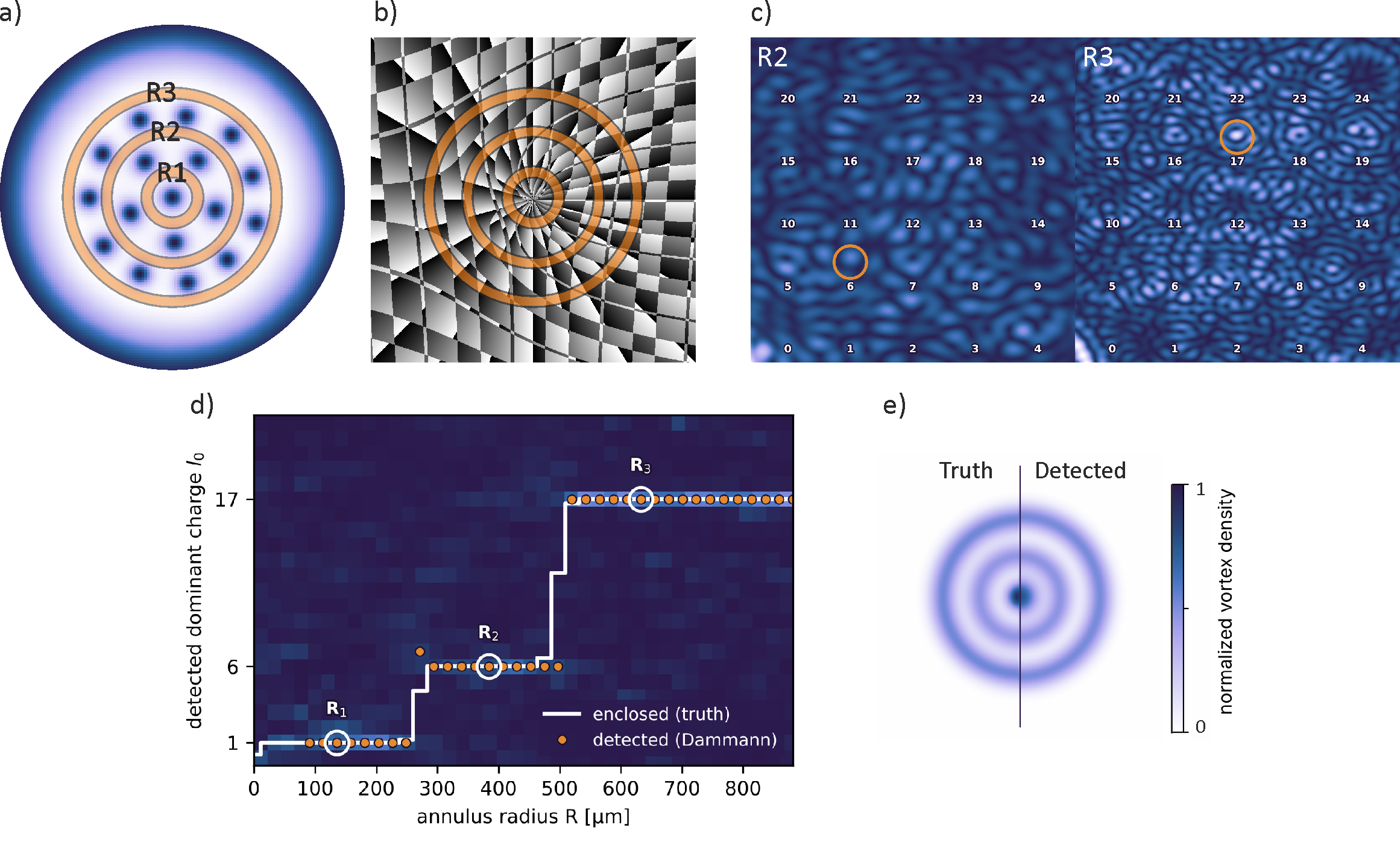}
\caption{Probing the local vortex density of the $q=17$ lattice: numerical simulation. a) Polariton condensate beam with the three annuli of radii $R_1$--$R_3$ and fixed width $W$. b) Dammann vortex grating on SLM2 with the three annuli, each displayed separately. The blazed grating filling the area outside the annulus is not shown (Dammann grating periods enlarged for clarity). c) Diffraction patterns averaged over 25 frames for $R_2$ and $R_3$. Circles mark the detected orders $l_0=6$ and $17$. d) Detected dominant charge $l_0$ versus annulus radius (dots) compared with the enclosed charge (line). Circles mark the values detected for the annuli $R_1$--$R_3$ shown in a) and b). e) Rotation-averaged vortex density: ground truth (left) and reconstructed from d) (right).}
\label{fig:Density}
\end{figure}

The separate OAM components observed for $q=17$ (Fig.~\ref{fig:Results}d) lead us to a possible extension of the proposed method. One could probe the incoming polariton condensate beam and obtain its vortex density (Fig.~\ref{fig:Density}). This can be achieved by superposing the Dammann grating displayed on the SLM2 with annular apertures that limit which part of the field is probed (Fig.~\ref{fig:Density}a, b). The annulus defines the part of the grating that remains unchanged, while the outer part, not belonging to the annulus, is blocked (amplitude mask) or filled with a blazed grating that steers the light away from the detection part of the setup. Therefore, only the portion of the polariton condensate beam passing through the annulus contributes to the detected diffraction pattern (Fig.~\ref{fig:Density}c). Importantly, in this work, we consider nonstationary and unpinned vortices, whose observation currently remains elusive in polariton condensate experiments \cite{Panico2023}.

We tested this numerically by simulating the full detection path of our setup for the $q=17$ lattice. By gradually changing the radius $R$ of the annulus with fixed width $W$, the annulus encloses an increasing number of vortices, and the detected dominant charge $l_0$ increases in steps each time a ring of vortices is crossed (Fig.~\ref{fig:Density}d). Each step, divided by the area between consecutive scan radii, gives the local vortex density (Fig.~\ref{fig:Density}e).

The presented simulation shows that the method gives access to the internal structure of the polariton condensate beam and the vortex lattice it contains, even when the single-shot resolution of the lattice geometry is lost, as a side effect of the time-averaged detection. The radial resolution is set by the annulus width $W$ or the scan step in $R$, whichever is larger. The experimental verification, including the influence of the setup imperfections, is left for future work.

\section{Conclusion}

In summary, we have demonstrated a proof-of-concept method for characterizing the orbital angular momentum (OAM) of complex vortex beams, designed for straightforward integration into modern exciton-polariton condensate setups. By utilizing a spatially multiplexed, modal-decomposition-based readout, our approach identifies the dominant topological charge of rotating, spatially complex vortex fields independently of their instantaneous orientation, i.e. in a regime where conventional interferometric and diffraction-shape-based methods become impractical. The proposed optical scheme also lends itself well to practical simplification and cost-effective deployment. Specifically, the second spatial light modulator (SLM2) can be replaced with a low-budget Digital Micromirror Device (DMD) using binary hologram encoding \cite{Cox2021}. Alternatively, if dynamic switching between detectable topological charge ranges is unnecessary, the displayed hologram can be replaced with a fixed phase grating. We note, however, that performing a complete OAM modal decomposition would require additionally resolving the radial mode index ($p$) of the Laguerre--Gaussian basis, which would further complicate the experimental setup. Looking forward, this diagnostic method holds significant potential for studying quantum turbulence and multi-vortex configurations in driven-dissipative polariton superfluids. In particular, extending this technique to single-shot measurements using gated intensified CCD (ICCD) cameras will allow researchers to capture stochastic vortex nucleation and transient topological states within individual condensate realizations \cite{Panico2023,Ma2020,Berger2020}. Beyond conventional cameras and photodiodes, emerging sensing technologies, such as neuromorphic event-based detectors \cite{weng-2026}, combined with structured light, indicate that specialized measurement tools tailored to the topology of light fields are on the horizon, promising direct, time-resolved access to vortex dynamics in quantum fluids of light.

\section*{Funding}
This research was funded in whole by the National Science Centre, Poland, 2022/45/B/ST7/01234. MP acknowledges the support from Academia Professorum Iuniorum, Wroc\l{}aw University of Science and Technology.

\section*{Author Contributions}
\textbf{J. Wro\'{n}ski}: Methodology, Investigation, Formal analysis, Software, Writing -- original draft, Writing -- review \& editing.
\textbf{J. Macura}: Software, Investigation (numerical simulations), Writing -- review \& editing.
\textbf{M. Pieczarka}: Conceptualization, Methodology, Supervision, Funding acquisition, Writing -- original draft, Writing -- review \& editing.
\textbf{M. Szatkowski}: Conceptualization, Methodology, Supervision, Funding acquisition, Writing -- original draft, Writing -- review \& editing.

\section*{Disclosures}
The authors declare no conflicts of interest.

\section*{Data Availability}
Data underlying the results presented in this paper are not publicly available at this time but may be obtained from the authors upon reasonable request.

\section*{Acknowledgments}
Grammarly was used for language editing of the manuscript. All content was verified by the authors. No research was done with AI assistance.

\section*{Supplemental document}
\label{Suppl:Rotations}
See Supplementary materials \cite{supplementary} for supporting content.

\bibliographystyle{unsrt}
\bibliography{references}

\end{document}